\documentclass[journal=nalefd,manuscript=letter]{achemso}
\setkeys{acs}{
	articletitle = true,
	maxauthors = 10
}

\usepackage[T1]{fontenc}

\usepackage{graphicx}% Include figure files
\usepackage{dcolumn}% Align table columns on decimal point
\usepackage{bm}% bold math
\usepackage{color}
\usepackage{amsmath,amssymb}
\usepackage{mathrsfs}
\usepackage{booktabs}
\usepackage{pifont}
\usepackage{xcolor}
\usepackage[version=3]{mhchem}
\usepackage{natbib}
\usepackage{soul}
\usepackage[caption=false]{subfig}
\usepackage{xtab,afterpage}
\usepackage{lipsum}
\usepackage{array}
\usepackage{multirow}

\title{Orbital-Order-Driven Altermagnetism with Tunable Spin Transport and Floquet-Engineered Odd-Parity Symmetries}
		
\author{Shantanu Pathak}
\affiliation{Department of Physics, Indian Institute of Technology Delhi, New Delhi 110016, India}
		\email{shantanu.pathak@physics.iitd.ac.in}
		
		\author{Saswata Bhattacharya}
		\affiliation{Department of Physics, Indian Institute of Technology Delhi, New Delhi 110016, India}
		\email{saswata@physics.iitd.ac.in}

\begin{document}

\begin{abstract}
	Altermagnetism offers a route to spin-polarized electronic states in compensated collinear magnets, with potential for spintronic applications. Here, we investigate orbital-order-driven altermagnetism across two-dimensional honeycomb magnets spanning \(d^1\)–\(d^7\) electronic configurations, excluding \(d^3\) and \(d^6\). The resulting monoclinic phases host pronounced nonrelativistic spin splitting, reaching 219 meV, and exhibit diverse even-parity altermagnetic symmetries, predominantly \(d\)-wave, with a distinct \(g\)-wave contribution in TiGeS\(_3\). We further demonstrate that these electronic states support substantial spin-dependent transport, with high spin polarization and large spin-splitter angles, highlighting their potential for charge-to-spin conversion. Going beyond the equilibrium altermagnetic phases, we employ Floquet engineering with circularly polarized light to transform the even-parity altermagnetic response into an odd-parity one. In particular, the driven systems exhibit \(p\)- and \(f\)-wave contributions to the total spin splitting, with odd-parity components dominating over the even-parity contributions. Our results establish orbital ordering as a route to altermagnetism across a broad range of electronic configurations and identify light-driven parity conversion as a means of extending its symmetry and spin-transport functionality.
\end{abstract}

%\keywords{twisted bilayer altermagnets, nonrelativistic spin splitting, DFT, $k\cdot p$ model, strain engineering, electric field tuning, spin transport, symmetry analysis}

\section{TOC graphic}
\begin{figure}[H] 
	\centering
	\includegraphics[width=0.85\textwidth]{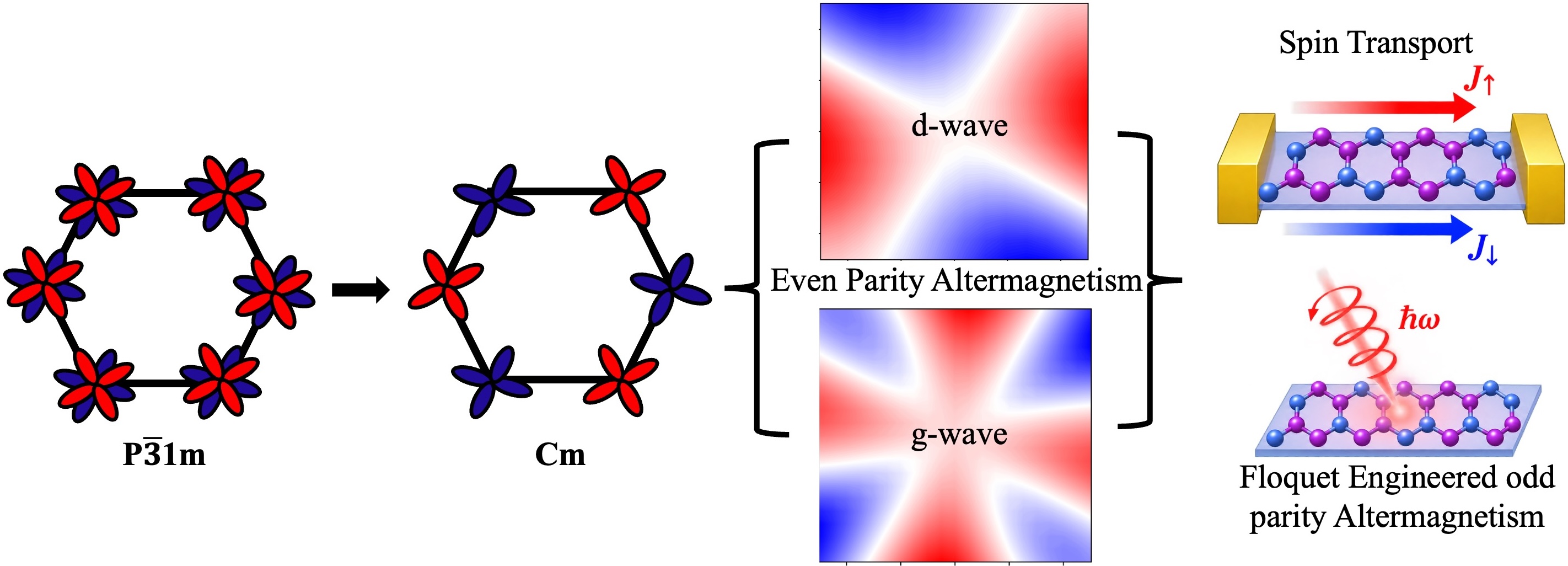}
\end{figure}

\maketitle

%\tableofcontents

\section{Introduction}
The conventional classification of magnetic materials into ferromagnets and antiferromagnets has recently been extended by the emergence of altermagnetism, a distinct class of compensated collinear magnetic order characterized by zero net magnetization and momentum-dependent spin splitting of electronic bands~\cite{smejkal2022emerging,smejkal2022beyond,mazin2022altermagnetism,hayami2019momentum}. While ferromagnets exhibit a net magnetic moment, conventional antiferromagnets generally retain spin-degenerate bands when their magnetic sublattices are related by appropriate symmetries. In altermagnets, oppositely polarized magnetic sublattices are connected by crystal rotations or other symmetry operations, giving rise to alternating spin splitting across the Brillouin zone despite the vanishing macroscopic magnetization~\cite{smejkal2022emerging,smejkal2022beyond,hayami2019momentum}. Depending on the underlying crystal and magnetic symmetries, the momentum dependence of the splitting can exhibit distinct even-parity wave symmetries, including $d$-, $g$-, and $i$-wave forms~\cite{smejkal2022beyond,hayami2019momentum,mazin2022altermagnetism}. Importantly, this nonrelativistic spin splitting originates from magnetic exchange and crystal symmetry and can persist in the absence of spin–orbit coupling (SOC), making altermagnetism particularly relevant to systems containing relatively light elements. These characteristics have stimulated interest in altermagnets for spintronic functionalities, including spin-current generation, magnetoresistance, and unconventional charge-to-spin conversion~\cite{smejkal2022giant,shao2021spin,pathak2026twisted}. Experimental observations of momentum-dependent band splitting in materials such as MnTe and CrSb have further established altermagnetism as an important direction in contemporary condensed-matter physics~\cite{lee2024mnTe,reimers2024crsb}. In parallel, two-dimensional van der Waals magnets provide an attractive platform in which magnetic, structural, and electronic degrees of freedom can be manipulated through external perturbations~\cite{burch2018magnetism,gibertini2019magnetic,haastrup2018computational,gjerding2021recent}. Understanding how these degrees of freedom can be exploited to generate and control altermagnetic states is therefore an important step toward their application in low-dimensional spintronics.

A promising route to controlling altermagnetic order is through the orbital degrees of freedom of transition-metal ions. The occupation and spatial orientation of $d$ orbitals shape the local electronic environment and influence magnetic exchange pathways, establishing an intimate connection between orbital, structural, and magnetic ordering. In orbitally degenerate systems, coupling between electronic and lattice degrees of freedom can drive symmetry-lowering distortions through the Jahn–Teller effect~\cite{kugel1982jahn}. The cooperative interplay between spin and orbital degrees of freedom is further captured by the Kugel–Khomskii framework~\cite{kugel1973orbital}, while the Goodenough–Kanamori rules connect orbital symmetry and occupation to magnetic exchange~\cite{kanamori1959superexchange}. More recently, orbital ordering has been identified as a microscopic route to altermagnetism, whereby inequivalent orbital occupations can break the relevant symmetries and generate unconventional momentum-dependent spin splitting~\cite{leeb2024orbital}. This mechanism has been demonstrated in the honeycomb monolayer VCl$_3$, where antiferro-orbital ordering accompanied by structural and polar distortions gives rise to a nematic $d$-wave altermagnetic state~\cite{camerano2025}. Subsequent work has explored the coupled magnetic and orbital order and associated magneto-orbital excitations in this material~\cite{camerano2025nano}. Related theoretical studies have also proposed crystal-field control as a design principle for orbital-order-driven altermagnetism~\cite{pathak2026universal}. Despite these advances, how orbital-order-driven altermagnetism evolves across different $d$-electron configurations, and how the orbital character of electronic states influences the resulting momentum-space spin-splitting symmetry, remain open questions. Furthermore, whether these distinct electronic textures can support useful spin-dependent transport and be manipulated through external driving remains to be explored.

In this work, we investigate orbital-order-driven altermagnetism, spin-dependent transport, and Floquet control in seven two-dimensional honeycomb magnets spanning the $d^1$, $d^2$, $d^4$, $d^5$, and $d^7$ electronic configurations. We examine how orbital ordering across this material family influences structural symmetry, magnetic properties, and momentum-dependent nonrelativistic spin splitting (NRSS). We characterize the magnitude and angular symmetry of the resulting spin-splitting textures and examine their relationship with the electronic states near the band edges. In particular, we investigate the orbital character and microscopic origins of the distinct band-edge spin-splitting textures in TiGeS$_3$. We further evaluate the spin-dependent transport properties of these systems in terms of spin polarization and the spin-splitter angle. Finally, motivated by recent developments in Floquet engineering and theoretical demonstrations of light-induced odd-parity altermagnetic states~\cite{Oka2019,Bukov2015,liu2026odd,zhu2026floquet,Li2026Floquet}, we employ circularly polarized light within a Floquet framework to explore the dynamical modification of the equilibrium even-parity altermagnetic states and the emergence of odd-parity spin splitting, including $p$- and $f$-wave contributions. By connecting orbital ordering with nonrelativistic spin splitting, spin-dependent transport, and light-induced symmetry control, this study provides a broader understanding of the generation and manipulation of altermagnetic responses in two-dimensional transition-metal-based honeycomb magnets.

\section{Results and Discussion}

\subsection{Orbital ordering and structural stability of the monoclinic phase}
\begin{figure*}[t]
	\centering
	\includegraphics[width=\textwidth]
	{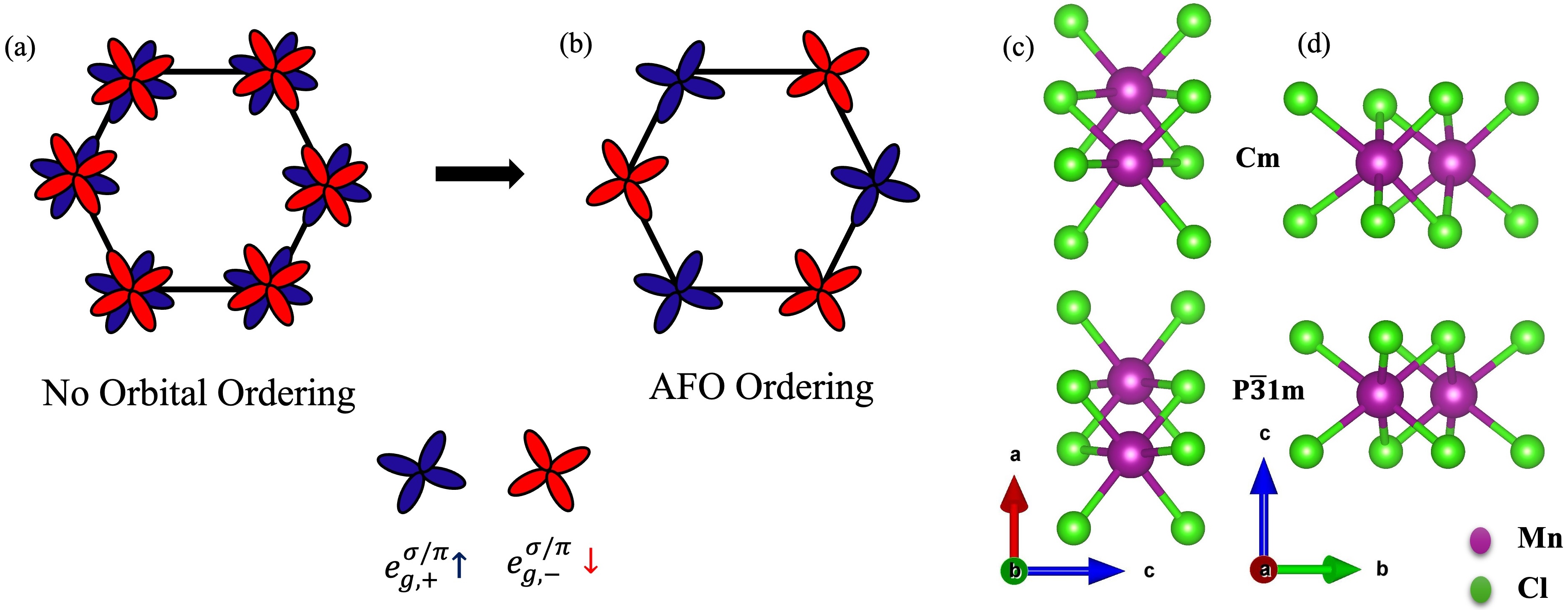}
	\caption{
		Schematic illustration of antiferro-orbital ordering and
		the associated structural transformation in monolayer
		MnCl$_3$. (a,b) Schematic representations of the
		orbitally unordered and AFO configurations, respectively,
		on the honeycomb lattice. In the AFO configuration, two
		distinct orbital occupations alternate between the two
		magnetic sublattices. (c,d) Crystal structures of the
		relaxed monoclinic $Cm$ phase and the trigonal
		$P\bar{3}1m$ parent phase, respectively. For each phase,
		the left and right panels show views along the
		crystallographic $b$- and $a$-axes, respectively.
		Mn and Cl atoms are represented by purple and green
		spheres, respectively. The arrows in the orbital
		schematic indicate the corresponding orbital occupations.
	}
	\label{fig:orbital_ordering}
\end{figure*}

The transition-metal-based honeycomb monolayers considered in this work provide a platform for investigating the interplay between orbital, magnetic, and structural degrees of freedom. In these systems, the transition-metal ions form a honeycomb network coordinated by surrounding ligands, giving rise to partially occupied \(3d\) or \(4d\) electronic manifolds. The orbital degeneracy associated with these partially occupied states provides an opportunity for electronic symmetry breaking through orbital ordering. As illustrated in Fig.~\ref{fig:orbital_ordering}(a,b), the high-symmetry configuration exhibits orbital degeneracy [Fig.~\ref{fig:orbital_ordering}(a)], which is lifted upon orbital ordering, resulting in an alternating arrangement of distinct orbital occupations [Fig.~\ref{fig:orbital_ordering}(b)]. Specifically, the six transition-metal sites surrounding a honeycomb hexagon are divided into two magnetic sublattices: sites 1, 3, and 5 exhibit one dominant orbital occupation, while sites 2, 4, and 6 exhibit the other. This alternating arrangement is referred to as antiferro-orbital (AFO) ordering. In this work, we investigate the AFO configuration coupled to antiferromagnetic (AFM) ordering, hereafter referred to as the AFO–AFM phase. Previous studies on VCl\(_3\) have highlighted the importance of orbital ordering in determining the symmetry and nonrelativistic spin-splitting characteristics of honeycomb magnets~\cite{camerano2025}. Building on this symmetry-based perspective, we consider AFO–AFM configurations to explore the associated electronic and structural symmetry breaking across the investigated material family.

To establish the orbital-ordered configurations, we employ occupation-matrix control within DFT+\(U\), following the approach of Allen and Watson~\cite{allen2014occupation}. Starting from the high-symmetry trigonal \(P\bar{3}1m\) structures, distinct orbital occupations are initialized on the two magnetic sublattices to establish the AFO configuration. The structures are then relaxed while maintaining the prescribed orbital occupations. This relaxation is accompanied by ionic displacements and distortions of the transition-metal coordination octahedra, resulting in a reduction of the crystallographic symmetry from trigonal \(P\bar{3}1m\) to monoclinic \(Cm\). The resulting structural transformation is illustrated for MnCl\(_3\) in Fig.~\ref{fig:orbital_ordering}(c,d), showing the relaxed monoclinic and parent trigonal structures, respectively. Subsequently, the occupation-matrix constraint is removed, and the monoclinic structures are further relaxed without constraining the orbital occupations. Importantly, both the AFO orbital arrangement and monoclinic symmetry are retained after this unconstrained relaxation, demonstrating that the AFO configuration persists as a symmetry-broken self-consistent solution.

The changes in the crystal-field energy levels upon structural distortion are examined for all seven systems, with the corresponding results presented in SI Section~S1~\cite{SI}. The comparison between the trigonal and monoclinic structures reveals material-dependent modifications of the crystal-field levels, including the lifting of orbital degeneracies and changes in the orbital energy separations. To further characterize the orbital occupations, we analyse the diagonal elements of the occupation matrices for both magnetic sites and spin channels, as presented in SI Section~S2~\cite{SI}. These occupation matrices reveal distinct dominant orbital occupations on the two magnetic sublattices in the relaxed \(Cm\) structures, providing further evidence of the AFO character of the resulting phases. For clarity, only the diagonal occupation-matrix elements are included in the tabulated data; the off-diagonal elements, which reflect mixing between local \(d\)-orbital components, are not tabulated.

\begin{table*}[t]
	\centering
	\caption{
		Electronic configurations and spin configurations of the magnetic transition-metal ions in the investigated monolayers. The formal oxidation states of Ti in TiPS\(_3\) and TiGeS\(_3\) account for the P–P and Ge–Ge bonds in their respective ligand frameworks.
	}
	\label{tab:materials}
	\begin{tabular}{lccccc}
		\hline\hline
		Material & Magnetic ion & Oxidation state &
		$d$ configuration & Spin configuration & Orbital order \\
		\hline
		TiCl$_3$  & Ti & $+3$ & $d^1$ & Spin-polarized & AFO \\
		TiPS$_3$  & Ti & $+2$ & $d^2$ & High spin & AFO \\
		TiGeS$_3$ & Ti & $+3$ & $d^1$ & Spin-polarized & AFO \\
		VBr$_3$   & V  & $+3$ & $d^2$ & High spin & AFO \\
		MnCl$_3$  & Mn & $+3$ & $d^4$ & High spin & AFO \\
		RuCl$_3$  & Ru & $+3$ & $d^5$ & Low spin & AFO \\
		NiCl$_3$  & Ni & $+3$ & $d^7$ & High spin & AFO \\
		\hline\hline
	\end{tabular}
\end{table*}

The seven investigated systems span \(d^1\), \(d^2\), \(d^4\), \(d^5\), and \(d^7\) configurations. The \(d^1\) systems exhibit spin-polarized configurations, while the \(3d\) systems with \(d^2\), \(d^4\), and \(d^7\) configurations adopt high-spin states. In contrast, RuCl\(_3\) (\(4d^5\)) exhibits a low-spin state. These assignments are consistent with the calculated magnetic moments and orbital occupations. The corresponding electronic configurations, oxidation states, and spin states are summarized in Table~\ref{tab:materials}.

The energetic stability of the monoclinic \(Cm\) structures was examined by comparing their total energies with those of the corresponding trigonal \(P\bar{3}1m\) phases using PBE+\(U\). All seven systems exhibit lower energies in the \(Cm\) phase for the considered AFM configurations, with energy differences ranging from 4.5 to 1235 meV per simulation cell (SI Section~S3)~\cite{SI}. Furthermore, HSE06 calculations for the monoclinic \(Cm\) structures show that the AFM configuration is energetically favoured over the FM configuration in all seven systems at their respective selected biaxial strain conditions (SI Section~S3)~\cite{SI}. The dynamical stability of these \(Cm\) structures was investigated using phonon calculations, which reveal no imaginary frequencies throughout the Brillouin zone (SI Section~S4)~\cite{SI}. Their thermal stability was further examined through ab initio molecular dynamics simulations at 300 K for 20 ps, showing that the monoclinic structures retain their principal structural features under the simulated conditions (SI Section~S5)~\cite{SI}.

Together, these results establish a family of orbital-ordered monoclinic honeycomb monolayers with persistent AFO configurations and favourable energetic, dynamical, and thermal stability. This provides the foundation for investigating their electronic structures and symmetry-dependent nonrelativistic spin-splitting properties.

\subsection{Electronic structure and orbital-dependent nonrelativistic spin splitting}

\begin{figure*}[t]
	\centering
	\includegraphics[width=\textwidth]
	{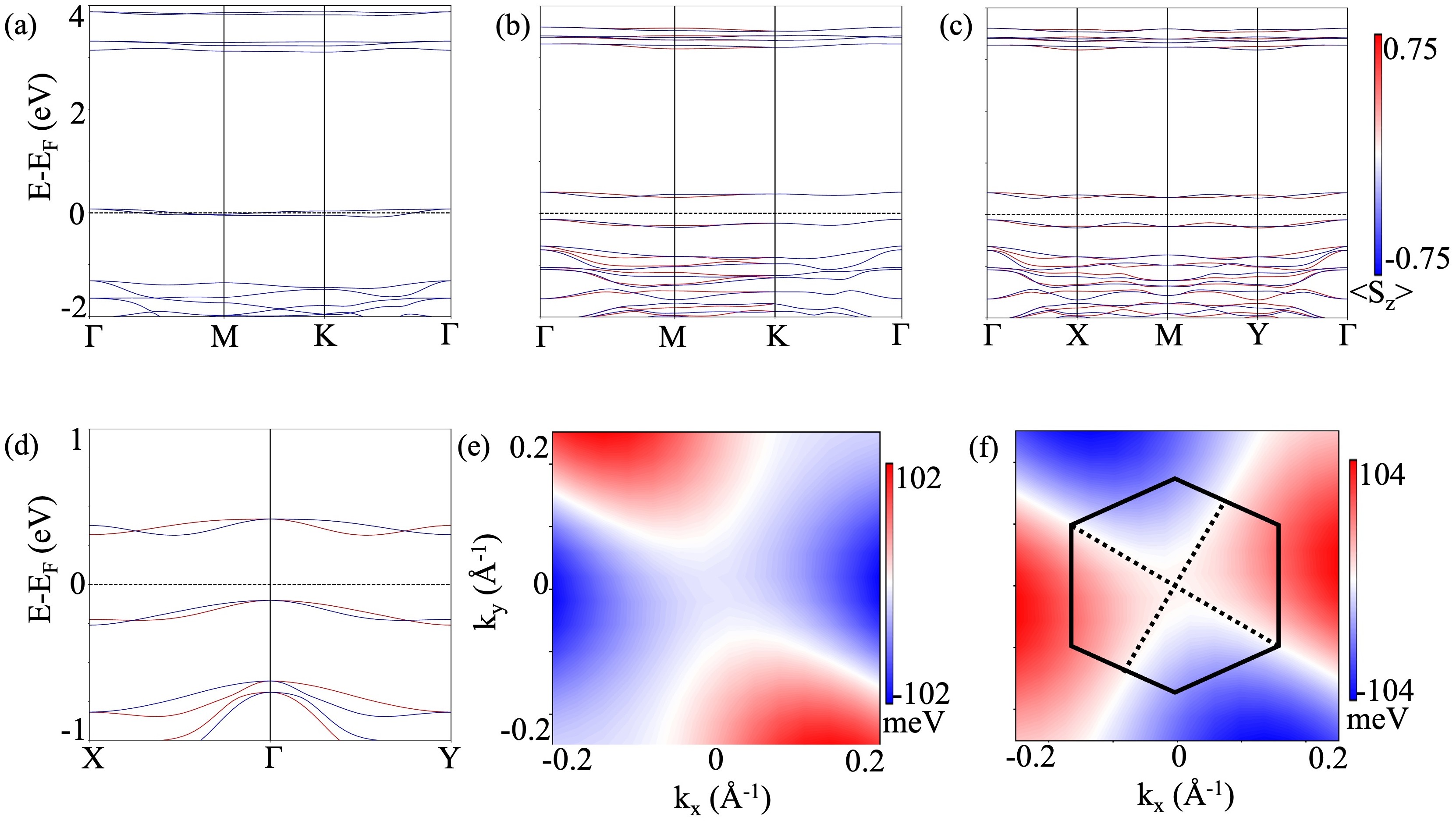}
	\caption{
		Electronic band structures and nonrelativistic spin-splitting textures of monolayer MnCl$_3$. (a) Band structure of the trigonal $P\bar{3}1m$ phase along the $\Gamma-M-K-\Gamma$ path. (b) Band structure of the monoclinic $Cm$ phase along the same path. (c) Spin-resolved band structure of the monoclinic phase along $\Gamma-X-M-Y-\Gamma$. (d) Band dispersion along $X-\Gamma-Y$, highlighting the momentum-dependent spin splitting. The colour scale represents the out-of-plane spin expectation value $\langle S_z\rangle$. (e,f) Momentum-resolved spin-splitting distributions at the VBM and CBM, respectively, showing characteristic d-wave textures. The spin splitting is calculated without SOC.
	}
	\label{fig:NRSS_MnCl3}
\end{figure*}

Having established the orbital-ordered monoclinic structures, we now examine their electronic properties and the emergence of nonrelativistic spin splitting (NRSS). Using MnCl\(_3\) as a representative system, we compare the band structures of the trigonal \(P\bar{3}1m\) and monoclinic \(Cm\) phases along the corresponding \(\Gamma-M-K-\Gamma\) paths [Fig.~\ref{fig:NRSS_MnCl3}(a,b)]. While the trigonal phase retains spin-degenerate bands, pronounced spin splitting emerges in the monoclinic phase, even in the absence of spin–orbit coupling (SOC). This comparison demonstrates how AFO-associated symmetry lowering modifies the symmetry constraints on the electronic bands, allowing NRSS to emerge.

To further characterize the momentum dependence of NRSS in the monoclinic phase, we examine the spin-resolved band structures along the \(\Gamma-X-M-Y-\Gamma\) and \(X-\Gamma-Y\) paths [Fig.~\ref{fig:NRSS_MnCl3}(c,d)]. The colour scale represents the out-of-plane spin expectation value, \(\langle S_z\rangle\), highlighting the opposite spin polarizations of the split bands. The momentum-dependent spin splitting, defined by Eq.~\ref{eq:main_DeltaE}, reveals a pronounced anisotropy, with vanishing or strongly suppressed splitting along selected directions. The corresponding two-dimensional spin-splitting distributions at the valence-band maximum (VBM) and conduction-band minimum (CBM) are shown in Fig.~\ref{fig:NRSS_MnCl3}(e,f), respectively. Both band edges exhibit characteristic \(d\)-wave spin-splitting textures, with alternating signs across different regions of the Brillouin zone.

\begin{figure*}[t]
	\centering
	\includegraphics[width=\textwidth]
	{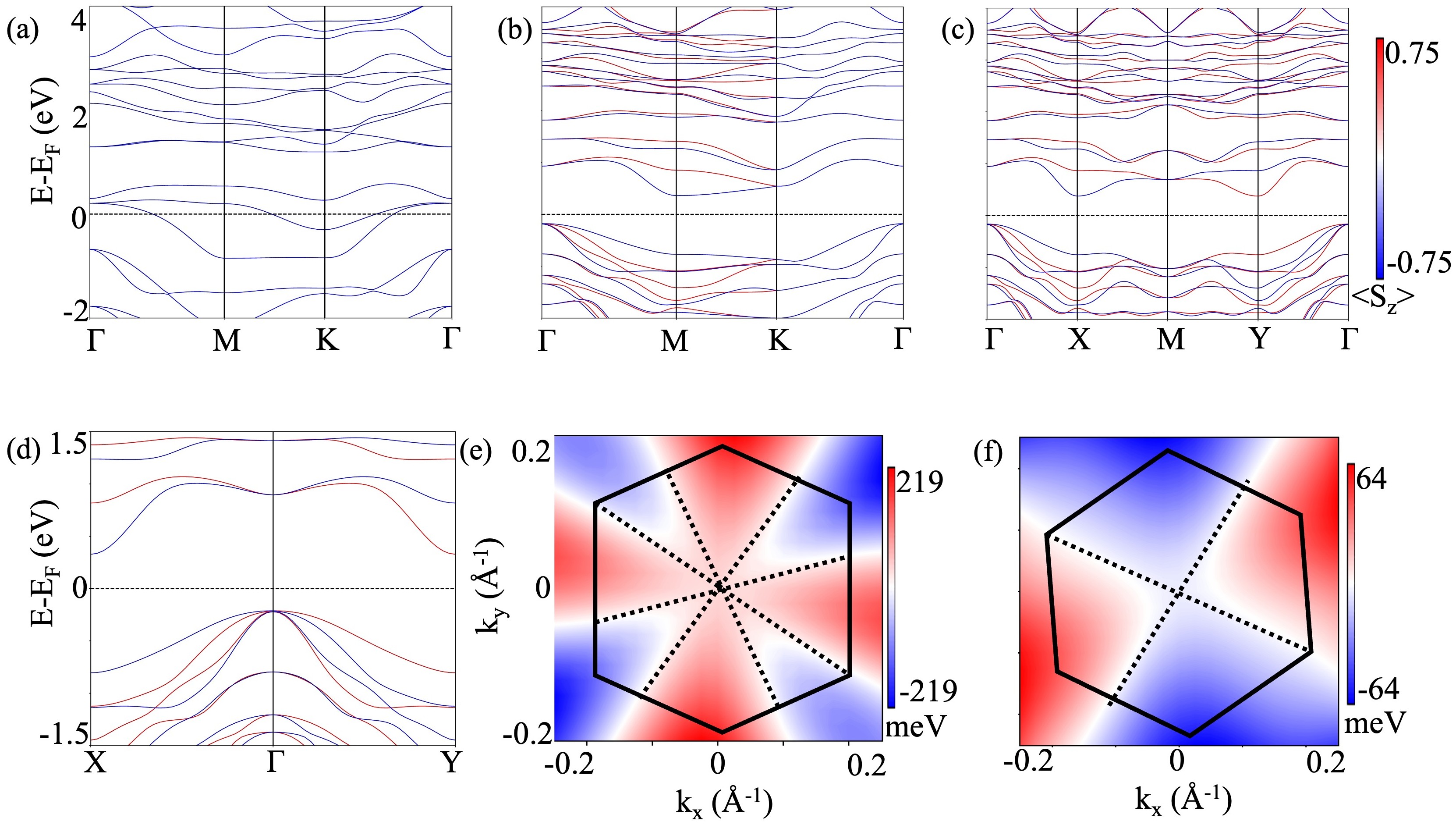}
	\caption{
		Electronic band structures and band-edge-dependent nonrelativistic spin-splitting textures of monolayer TiGeS$_3$. (a) Band structure of the trigonal $P\bar{3}1m$ phase along the $\Gamma-M-K-\Gamma$ path. (b) Band structure of the monoclinic $Cm$ phase along the same path. (c) Spin-resolved band structure of the monoclinic phase along $\Gamma-X-M-Y-\Gamma$. (d) Band dispersion along $X-\Gamma-Y$, highlighting the momentum-dependent spin splitting. The colour scale represents the out-of-plane spin expectation value $\langle S_z\rangle$. (e,f) Momentum-resolved spin-splitting distributions at the VBM and CBM, respectively. The VBM exhibits a mixed angular texture with a dominant fourth-order, g-wave-like contribution, whereas the CBM exhibits a predominantly second-order, d-wave texture. The spin splitting is calculated without SOC.
	}
	\label{fig:NRSS_TiGeS3}
\end{figure*}

We next consider TiGeS\(_3\), which exhibits distinct spin-splitting textures at its two band edges. The band structures of the trigonal and monoclinic phases, together with the spin-resolved dispersions, are shown in Fig.~\ref{fig:NRSS_TiGeS3}(a–d). Similar to MnCl\(_3\), pronounced NRSS emerges in the monoclinic phase. However, the VBM and CBM exhibit markedly different momentum-space spin-splitting textures [Fig.~\ref{fig:NRSS_TiGeS3}(e,f)]. The VBM displays a mixed angular character with a dominant \(g\)-wave-like contribution, whereas the CBM retains a predominantly \(d\)-wave texture. This contrasting behaviour demonstrates that the angular character of NRSS can depend on the band edge within the same monoclinic magnetic structure.

To quantify these distinct angular textures, we define the nonrelativistic spin splitting as
\begin{equation}
	\Delta E(\mathbf{k})=
	E_{\uparrow}(\mathbf{k})-E_{\downarrow}(\mathbf{k}),
	\label{eq:main_DeltaE}
\end{equation}
where $E_{\uparrow}(\mathbf{k})$ and $E_{\downarrow}(\mathbf{k})$ denote the spin-resolved band energies. The angular dependence of the spin splitting at a fixed radial momentum $k$ is analysed through a Fourier-harmonic expansion,
\begin{equation}
	\Delta E(k,\theta)=C_0(k)+
	\sum_{m=2,4,\ldots}
	\left[
	C_m(k)\cos(m\theta)+
	S_m(k)\sin(m\theta)
	\right],
	\label{eq:main_fourier}
\end{equation}
where $\theta$ is the polar angle of the in-plane wave vector. The amplitude of the $m$th angular harmonic is given by
\begin{equation}
	A_m(k)=\sqrt{C_m(k)^2+S_m(k)^2}.
	\label{eq:main_Am}
\end{equation}
The second- and fourth-order harmonics correspond to d-wave and g-wave angular contributions, respectively. For the symmetry-adapted coordinate system used in the analysis of TiGeS$_3$, the allowed angular dependence reduces to even sine harmonics, with the constant term vanishing. The corresponding symmetry constraints and detailed angular decomposition are provided in SI Section~S6~\cite{SI}.

The angular-harmonic analysis further quantifies the distinct spin-splitting characters of the two band edges in TiGeS\(_3\). At the VBM, the fourth-order harmonic amplitude (\(A_4=181.29\) meV) exceeds the second-order contribution (\(A_2=152.54\) meV), with the fourth-order component accounting for 58.31\% of the fitted harmonic power. In contrast, the CBM is predominantly \(d\)-wave, with \(A_2=148.60\) meV and \(A_4=38.36\) meV; the second-order component contributes 92.63\% of the fitted harmonic power. Thus, the VBM exhibits a mixed texture with a dominant \(g\)-wave-like contribution, whereas the CBM remains predominantly \(d\)-wave. The radial dependence of these harmonics and the corresponding fitting analysis are provided in SI Section~S6~\cite{SI}.

\begin{table}[t]
	\centering
	\caption{Maximum magnitudes of the nonrelativistic spin splitting at the valence-band maximum (VBM) and conduction-band minimum (CBM) for the investigated monoclinic monolayers. The angular character denotes the dominant spin-splitting texture at each band edge. The maximum splitting is defined as $\Delta E_{\max}=\max_{\mathbf{k}}|\Delta E(\mathbf{k})|$.}
	\label{tab:NRSS_max_splitting}
	\begin{tabular}{lcccc}
		\hline\hline
		Material & VBM (meV) & CBM (meV) & VBM texture & CBM texture \\
		\hline
		TiCl$_3$  & 94  & 53  & d-wave & d-wave \\
		TiPS$_3$  & 47  & 34  & d-wave & d-wave \\
		TiGeS$_3$ & 219 & 64  & g-wave-dominant & d-wave \\
		VBr$_3$   & 43  & 62  & d-wave & d-wave \\
		MnCl$_3$  & 102 & 104 & d-wave & d-wave \\
		RuCl$_3$  & 17  & 28  & d-wave & d-wave \\
		NiCl$_3$  & 72  & 83  & d-wave & d-wave \\
		\hline\hline
	\end{tabular}
\end{table}

The maximum magnitudes of the spin splitting at the two band edges further demonstrate the variation across the investigated material family. For TiGeS\(_3\), the maximum splitting reaches approximately 219 meV at the VBM and 64 meV at the CBM, while MnCl\(_3\) exhibits corresponding values of 102 and 104 meV, respectively. To enable a consistent comparison, the maximum splitting magnitudes for all seven materials are evaluated using the same \(15\times15\times1\) momentum mesh and are summarized in Table~\ref{tab:NRSS_max_splitting}. Among the investigated systems, TiGeS\(_3\) exhibits the largest VBM splitting, whereas its CBM splitting is comparatively smaller. In the remaining six materials, both band edges exhibit \(d\)-wave spin-splitting textures. The distinct VBM and CBM behaviour of TiGeS\(_3\) therefore represents a band-edge-dependent feature within the investigated material family.

To understand the contrasting spin-splitting textures in TiGeS\(_3\), we further investigate the orbital character of the band-edge states. The orbital projections reveal that the VBM is predominantly derived from S-\(p\) states, with an appreciable Ti-\(d\) contribution, whereas the CBM is primarily Ti-\(d\)-derived. Quantitatively, the Wannier-projected weights within the analysed momentum-space region show that the VBM contains 69.54\% S-\(p\), 27.55\% Ti-\(d\), and 2.91\% Ge-\(p\) character. In comparison, the CBM contains 81.98\% Ti-\(d\), 15.15\% S-\(p\), and 2.87\% Ge-\(p\) character. The momentum-dependent orbital projections also exhibit correlations with the spin-splitting distributions. In particular, the Pearson correlation between the spin splitting and Ti-\(d\) weight is 0.784 for the VBM and 0.961 for the CBM, while the corresponding correlations with S-\(p\) weight are \(-0.655\) and \(-0.733\), respectively. These correlations highlight the association between the orbital composition and the momentum-dependent spin splitting. The detailed orbital-resolved density of states, orbital weights, and momentum-dependent correlations are provided in SI Section~S6~\cite{SI}.

To further explore the role of inter-orbital hybridization, we performed selective hopping-channel sensitivity tests using the 34-Wannier Hamiltonian. Selected Ti-\(d\)/S-\(p\) hopping channels were suppressed for the VBM- and CBM-sensitive sets, and the resulting changes in the angular-harmonic amplitudes were analysed. Suppressing the VBM-sensitive set reduces the fourth-order VBM harmonic amplitude from 186.68 to 92.31 meV (50.6\%), whereas suppressing the CBM-sensitive set reduces the second-order CBM harmonic amplitude from 110.79 to 42.32 meV (61.8\%). These results highlight the substantial influence of selected Ti–S hybridization channels on the spin-splitting textures of the S-\(p\)-rich VBM and Ti-\(d\)-dominated CBM. Furthermore, increasing \(U_{\mathrm{eff}}\) drives the VBM texture from \(d\)-wave dominance at 3.0 eV, through a nearly balanced regime at 3.5 eV, to \(g\)-wave dominance at 4.0 and 4.5 eV. This evolution is accompanied by a redistribution of orbital character from Ti-\(d\) to S-\(p\) states, while the CBM retains its predominantly \(d\)-wave character. The decreasing separation between the two upper valence bands further motivates a coupled two-band \(k\cdot p\) description, which reproduces the four spin-resolved valence branches near \(\Gamma\) with meV-scale accuracy. In contrast, the well-isolated CBM is captured by a single-band expansion. Further details, including orbital-pair selection, orbital-weight changes, eigenstate tracking, Hubbard-interaction dependence, and effective \(k\cdot p\) modelling of the VBM and CBM, are provided in SI Section~S6~\cite{SI}.

For completeness, the maximum spin-splitting magnitudes and corresponding angular characters across the seven investigated materials are summarized in Table~\ref{tab:NRSS_max_splitting}. The results establish \(d\)-wave NRSS as the predominant behaviour across the investigated orbital-ordered monoclinic honeycomb monolayers. TiGeS\(_3\), however, exhibits a distinct band-edge-dependent response, with a mixed but \(g\)-wave-dominant VBM texture and a predominantly \(d\)-wave CBM texture. Together, the orbital projections, Wannier hopping analysis, and effective-model results highlight the important roles of orbital character, inter-orbital hybridization, and electronic correlations in shaping momentum-dependent spin splitting. These findings demonstrate that orbital ordering provides a route to realizing distinct band-edge-dependent NRSS textures within a single two-dimensional altermagnetic material.

\subsection{Spin transport and charge-to-spin conversion}

Having established the spin-splitting characteristics of the monoclinic systems, we next investigate their spin-dependent transport properties using the spin-resolved conductivity tensors. The charge and physical spin conductivity tensors are obtained from the independent spin-up and spin-down contributions as
\begin{equation}
	\sigma_{ij}^{c}
	=
	\sigma_{ij}^{\uparrow}
	+
	\sigma_{ij}^{\downarrow},
	\qquad
	\sigma_{ij}^{s}
	=
	\frac{\hbar}{2e}
	\left(
	\sigma_{ij}^{\uparrow}
	-
	\sigma_{ij}^{\downarrow}
	\right),
	\label{eq:ST_charge_spin_conductivity}
\end{equation}
where \(i,j\in\{x,y\}\), and the spin current is polarized along the spin-quantization axis \(z\). Since spin–orbit coupling is neglected in the present collinear calculations, the spin-up and spin-down channels remain independently conserved. Their unequal contributions can therefore give rise to finite longitudinal and transverse spin conductivity components.

\begin{figure*}[ht]
	\centering
	\includegraphics[width=\textwidth]{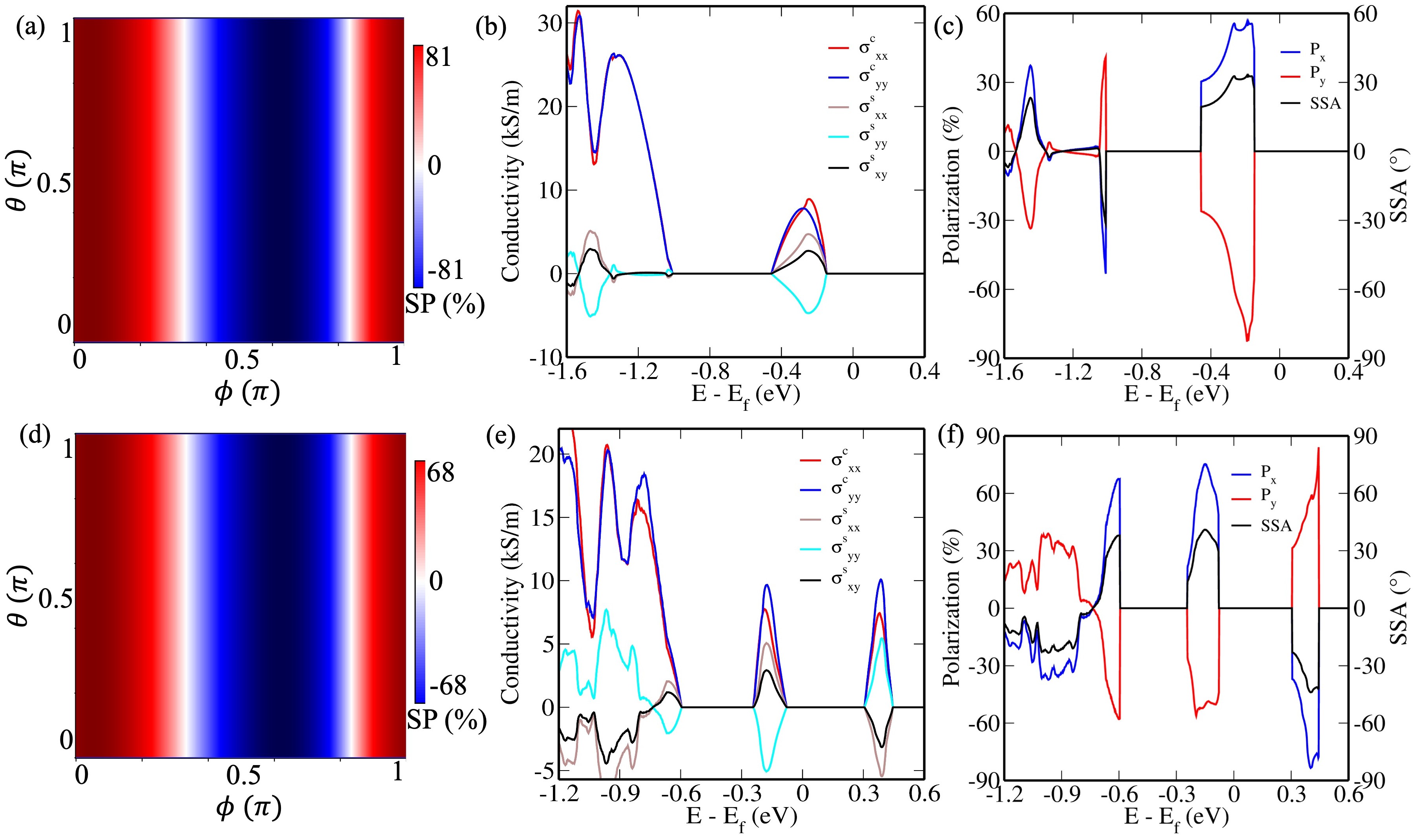}
	\caption{
		Spin-dependent transport properties of (a--c) TiCl$_3$ and
		(d--f) MnCl$_3$ in the monoclinic $Cm$ phase.
		(a,d) Directional spin-polarization maps
		$SP_{\hat n}(\theta,\phi)$ evaluated at
		$E-E_F=-0.18$~eV.
		(b,e) Energy-dependent longitudinal charge conductivities
		$\sigma_{xx}^{c}$ and $\sigma_{yy}^{c}$, longitudinal spin
		conductivities $\sigma_{xx}^{s}$ and $\sigma_{yy}^{s}$,
		and transverse spin conductivity $\sigma_{xy}^{s}$. The spin conductivity is expressed in units of \((\hbar/2e)\,\mathrm{kS\,m^{-1}}\), while the charge conductivity is expressed in \(\mathrm{kS\,m^{-1}}\). (c,f) Energy-dependent longitudinal spin polarizations $P_x$ and $P_y$, together with the spin-splitter angle (SSA).
	}
	\label{fig:spin_transport_main}
\end{figure*}

Fig.~\ref{fig:spin_transport_main}(b,e) compares the spin and charge conductivity spectra of TiCl\(_3\) and MnCl\(_3\). We show the longitudinal charge conductivity components, \(\sigma_{xx}^{c}\) and \(\sigma_{yy}^{c}\), together with the longitudinal spin conductivity components, \(\sigma_{xx}^{s}\) and \(\sigma_{yy}^{s}\), and the transverse spin conductivity, \(\sigma_{xy}^{s}\). The distinct energy dependence of these components reflects the material-dependent spin-resolved electronic structures, with finite \(\sigma_{xy}^{s}\) indicating a nonzero transverse spin-current response.

To quantify the spin polarization of the charge current, we define the polarization along an arbitrary direction \(\hat{n}\) as
\begin{equation}
	SP_{\hat{n}}(E)
	=
	\frac{\sigma_{\hat{n}}^{\uparrow}(E)-\sigma_{\hat{n}}^{\downarrow}(E)}
	{\sigma_{\hat{n}}^{\uparrow}(E)+\sigma_{\hat{n}}^{\downarrow}(E)}
	\times 100\%,
\end{equation}
where \(\sigma_{\hat{n}}^{\uparrow,\downarrow}\) are the spin-resolved charge conductivities projected along \(\hat{n}\). For the two in-plane Cartesian directions, the corresponding longitudinal spin polarizations are
\begin{equation}
	P_x(E)=
	\frac{\sigma_{xx}^{\uparrow}(E)-\sigma_{xx}^{\downarrow}(E)}
	{\sigma_{xx}^{\uparrow}(E)+\sigma_{xx}^{\downarrow}(E)}
	\times 100\%,
\end{equation}
\begin{equation}
	P_y(E)=
	\frac{\sigma_{yy}^{\uparrow}(E)-\sigma_{yy}^{\downarrow}(E)}
	{\sigma_{yy}^{\uparrow}(E)+\sigma_{yy}^{\downarrow}(E)}
	\times 100\%.
\end{equation}
The sign of the polarization identifies the dominant spin channel under the adopted spin-quantization convention, while its magnitude quantifies the degree of spin selectivity.

For TiCl\(_3\) and MnCl\(_3\), we further investigate the directional dependence of spin polarization by projecting the conductivity tensor along an arbitrary direction,
\begin{equation}
	\hat{n}=(\sin\theta\cos\phi,\sin\theta\sin\phi,\cos\theta).
\end{equation}
The corresponding spin-resolved projected conductivities are given by
\begin{equation}
	\sigma_{\hat{n}}^{\uparrow,\downarrow}
	=
	\sum_{i,j} n_i\,\sigma_{ij}^{\uparrow,\downarrow}\,n_j,
\end{equation}
which determine the angular dependence of \(SP_{\hat{n}}\). The resulting directional polarization maps, evaluated at \(E-E_F=-0.18\) eV, are presented in Fig.~\ref{fig:spin_transport_main}(a,d). TiCl\(_3\) exhibits a large positive spin polarization of approximately \(+81\%\), whereas MnCl\(_3\) exhibits a large negative polarization of approximately \(-68\%\). Thus, both systems exhibit strongly spin-polarized charge transport, but with opposite dominant spin-channel contributions under the adopted spin-quantization convention.

We further quantify the transverse spin response using the spin-splitter angle (SSA), defined as
\begin{equation}
	\theta_{xy}^{(s)}(E)
	=
	\tan^{-1}\left[
	\frac{2(2e/\hbar)\sigma_{xy}^{s}(E)}
	{\sigma_{xx}^{c}(E)}
	\right].
\end{equation}
Here, \(\sigma_{xy}^{s}\) is the transverse spin conductivity and \(\sigma_{xx}^{c}\) is the longitudinal charge conductivity. The factor of two follows the SSA convention adopted in this work. The SSA therefore quantifies the transverse spin response relative to the longitudinal charge-current response, with its sign and magnitude reflecting the direction and strength of the transverse response, respectively.

The energy-dependent \(P_x\), \(P_y\), and SSA spectra are shown in Fig.~\ref{fig:spin_transport_main}(c,f). Importantly, these quantities should be considered together with the corresponding conductivity magnitudes, since a large spin polarization or SSA alone does not necessarily imply an appreciable spin-current response. For TiCl\(_3\), at \(E-E_F=-0.18\) eV, we obtain \(P_x=+55.9\%\), \(P_y=-80.6\%\), and an SSA of \(+32.9^\circ\). At this energy, the longitudinal charge conductivities are \(\sigma_{xx}^{c}=5.033\times10^{3}\) and \(\sigma_{yy}^{c}=3.492\times10^{3}\) S\,m\(^{-1}\), while the corresponding spin conductivities are \(\sigma_{xx}^{s}=+2.815\times10^{3}\) and \(\sigma_{yy}^{s}=-2.815\times10^{3}\), in units of \((\hbar/2e)\,\mathrm{S\,m^{-1}}\). The transverse spin conductivity is \(\sigma_{xy}^{s}=+1.625\times10^{3}\,(\hbar/2e)\,\mathrm{S\,m^{-1}}\). Similarly, MnCl\(_3\) exhibits \(P_x=+65.6\%\), \(P_y=-52.1\%\), and an SSA of \(+37.1^\circ\) at the same energy. Its longitudinal charge conductivities are \(\sigma_{xx}^{c}=7.650\times10^{3}\) and \(\sigma_{yy}^{c}=9.628\times10^{3}\) S\,m\(^{-1}\), whereas the corresponding spin conductivities are \(\sigma_{xx}^{s}=+5.018\times10^{3}\) and \(\sigma_{yy}^{s}=-5.018\times10^{3}\), in units of \((\hbar/2e)\,\mathrm{S\,m^{-1}}\). The transverse spin conductivity is \(\sigma_{xy}^{s}=+2.897\times10^{3}\,(\hbar/2e)\,\mathrm{S\,m^{-1}}\). These results demonstrate that substantial spin polarization and large SSA coexist with appreciable longitudinal and transverse spin conductivity responses. Furthermore, the opposite signs of \(P_y\) in the two systems highlight the material-dependent nature of their anisotropic spin-polarization characteristics. The spin-dependent transport properties of the remaining monoclinic systems, namely TiPS\(_3\), VBr\(_3\), TiGeS\(_3\), RuCl\(_3\), and NiCl\(_3\), are presented in Section S7 of the SI~\cite{SI}.

\subsection{Floquet-induced odd-parity spin splitting}

To explore the optical control of altermagnetic spin-splitting textures, we investigate the response of the monoclinic \(Cm\) monolayers to out-of-plane circularly polarized light (CPL). The effect of the time-periodic optical field is incorporated into the spin-resolved Wannier tight-binding Hamiltonians through the Peierls substitution, followed by the construction of an effective Floquet Hamiltonian using the high-frequency van Vleck expansion. We consider a photon energy of \(\hbar\omega=9.0\) eV and a vector-potential amplitude of \(A_0=0.4\) Å\(^{-1}\), with the light propagating along the out-of-plane direction. The photon energy is chosen following the off-resonant driving strategy discussed in Ref.~\cite{Li2026Floquet}, where a value of 9.0 eV was used to avoid hybridization between Floquet replicas. Both helicities of circular polarization are considered to examine their influence on the induced spin-splitting textures.

To characterize the momentum-space symmetry of the
light-induced spin splitting, we define
$\Delta E(\mathbf{k})=E_{\downarrow}(\mathbf{k})-
E_{\uparrow}(\mathbf{k})$ and decompose it into its
even- and odd-in-momentum contributions:
\begin{equation}
	\Delta E_{\mathrm{even}}(\mathbf{k}) =
	\frac{\Delta E(\mathbf{k})+\Delta E(-\mathbf{k})}{2},
	\label{eq:even_split}
\end{equation}
\begin{equation}
	\Delta E_{\mathrm{odd}}(\mathbf{k}) =
	\frac{\Delta E(\mathbf{k})-\Delta E(-\mathbf{k})}{2}.
	\label{eq:odd_split}
\end{equation}
The total spin splitting is consequently expressed as
\begin{equation}
	\Delta E(\mathbf{k}) =
	\Delta E_{\mathrm{even}}(\mathbf{k})+
	\Delta E_{\mathrm{odd}}(\mathbf{k}).
	\label{eq:total_split}
\end{equation}

\begin{figure*}[ht]
	\centering
	\includegraphics[width=\textwidth]{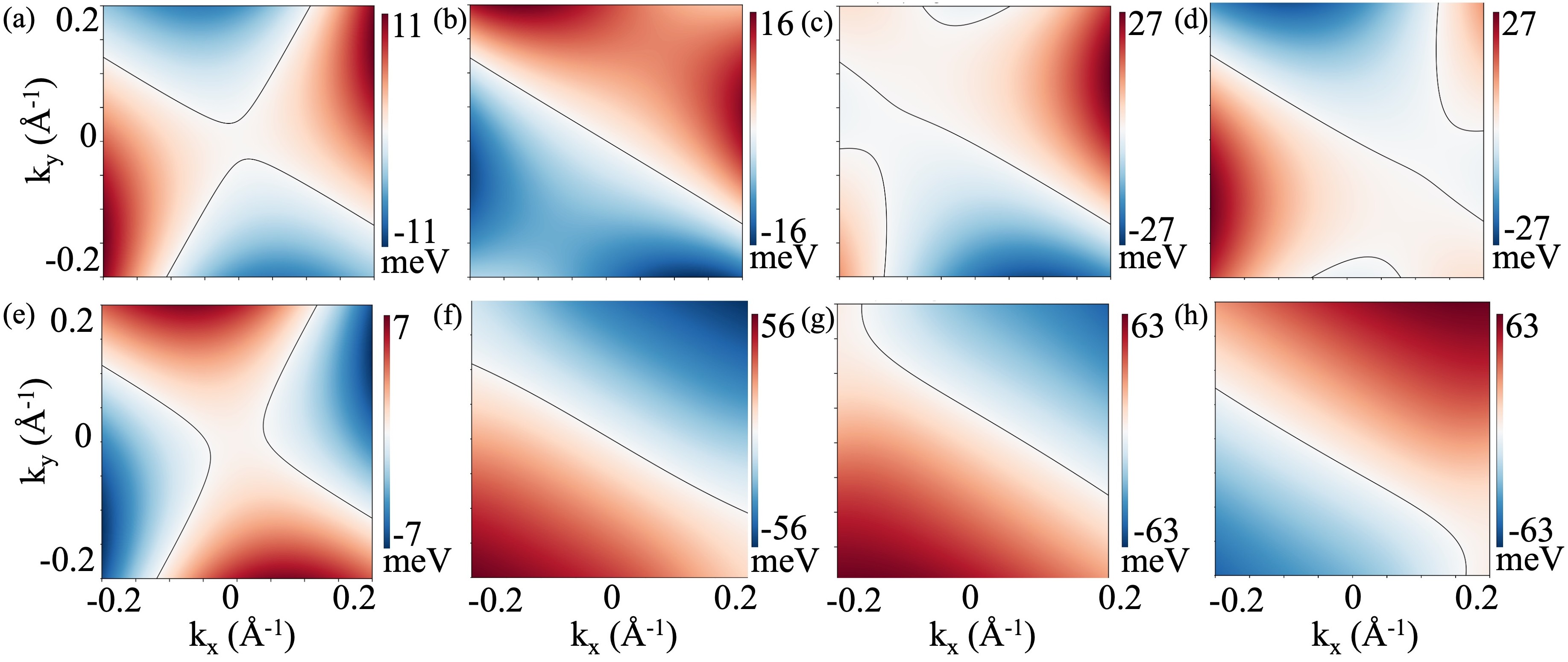}
	\caption{
		Floquet-engineered spin-splitting textures in monoclinic
		TiPS$_3$ under out-of-plane circularly polarized light
		with photon energy $\hbar\omega=9.0$~eV and
		vector-potential amplitude $A_0=0.4$~\AA$^{-1}$.
		Panels (a)--(d) show the results for Wannier band 15,
		while panels (e)--(h) correspond to Wannier band 16.
		(a), (e) Even-in-momentum components of the spin splitting,
		$\Delta E_{\mathrm{even}}(\mathbf{k})$.
		(b), (f) Odd-in-momentum components,
		$\Delta E_{\mathrm{odd}}(\mathbf{k})$.
		(c), (g) Total spin-splitting distributions
		$\Delta E(\mathbf{k})$ for helicity $\eta=+1$.
		(d), (h) Corresponding total spin-splitting distributions
		for the opposite helicity, $\eta=-1$.
		The even- and odd-in-momentum components are obtained
		from the total spin splitting using its symmetric and
		antisymmetric parts under the transformation
		$\mathbf{k}\rightarrow-\mathbf{k}$, respectively.
	}
	\label{fig:floquet_TiPS3}
\end{figure*}

Figure~\ref{fig:floquet_TiPS3} presents the calculated
Floquet-induced spin-splitting distributions for two
Wannier bands (bands 15 and 16) of monoclinic TiPS$_3$.
For each band, the even- and odd-in-momentum components
are shown separately, together with the total spin splitting
for the two opposite helicities of the incident light.
As shown in Figs.~\ref{fig:floquet_TiPS3}(a) and
\ref{fig:floquet_TiPS3}(e), the even components exhibit
momentum-space distributions that are symmetric under
$\mathbf{k}\rightarrow-\mathbf{k}$. In contrast, the
odd components in Figs.~\ref{fig:floquet_TiPS3}(b) and
\ref{fig:floquet_TiPS3}(f) change sign under this
transformation and display a pronounced momentum-dependent
variation. Their contribution is reflected in the corresponding
total spin-splitting distributions shown in
Figs.~\ref{fig:floquet_TiPS3}(c) and
\ref{fig:floquet_TiPS3}(g).

Notably, for Wannier band 16, the odd-in-momentum component
reaches approximately 56~meV, while the corresponding
total spin splitting reaches approximately 63~meV.
For band 15, the corresponding odd component and total
spin splitting reach approximately 16 and 27~meV,
respectively. These results demonstrate a substantial
odd-parity contribution to the Floquet-induced
spin-splitting texture in TiPS$_3$.

To further identify the symmetry of the induced
odd-parity texture, we performed an angular-harmonic
decomposition of the spin splitting up to $l=7$.
The calculated amplitudes reveal a pronounced dominance
of the $l=1$ harmonic, with an amplitude of 14.5~meV, whereas the $l=3$ contribution is 0.05~meV and the higher-order contributions are of the order of $10^{-3}$~meV or smaller. The strong dominance of the $l=1$ component over the higher odd-order harmonics establishes the leading $p$-wave character of the
Floquet-induced spin-splitting texture. This harmonic
analysis, together with the odd-in-momentum behaviour
of the calculated spin splitting, provides quantitative
evidence for the emergence of a $p$-wave altermagnetic
spin-splitting texture in monoclinic TiPS$_3$.

We further investigated the dependence of the induced
spin-splitting textures on the helicity of the incident
light. Figures~\ref{fig:floquet_TiPS3}(d) and
\ref{fig:floquet_TiPS3}(h) show the total spin splitting
for the opposite helicity, $\eta=-1$, corresponding to
the distributions in Figs.~\ref{fig:floquet_TiPS3}(c)
and~\ref{fig:floquet_TiPS3}(g), respectively.
Reversing the helicity reverses the colour distribution
of the spin-splitting texture, while its characteristic
magnitude remains comparable. This demonstrates the
helicity dependence of the Floquet-induced spin-splitting
texture and provides a means of controlling its momentum-space
distribution using the handedness of the incident CPL.

The same analysis was performed for the other six monoclinic systems, namely TiCl$_3$, VBr$_3$, RuCl$_3$, MnCl$_3$, NiCl$_3$, and TiGeS$_3$ (SI Section~S8)~\cite{SI}. Pronounced odd-in-momentum contributions are also obtained for TiCl$_3$, VBr$_3$, and RuCl$_3$, indicating that the light-induced odd-parity response is not exclusive to TiPS$_3$. In contrast, MnCl$_3$, NiCl$_3$, and TiGeS$_3$ exhibit comparatively weaker odd-in-momentum contributions, with their total spin-splitting distributions retaining a larger even-in-momentum contribution. These results demonstrate that the strength of the Floquet-induced odd-parity spin splitting depends on the material and its electronic structure.

To further explore the role of structural symmetry and light-propagation direction, we investigate bilayer MnCl\(_3\) in trigonal \(P\bar{3}1m\) and monoclinic \(C2/m\) structures. Interestingly, the trigonal bilayer exhibits an \(f\)-wave-like spin-splitting texture under out-of-plane circularly polarized light, whereas in-plane light propagation induces a \(p\)-wave-like texture. In contrast, the monoclinic bilayer exhibits a \(p\)-wave-like response for all three investigated light-propagation directions. These results demonstrate that the symmetry of Floquet-induced odd-parity spin splitting can be controlled through the structural configuration and propagation direction of the incident circularly polarized light. The corresponding spin-splitting distributions are provided in SI Section~S9~\cite{SI}.

\section{Conclusion}
In summary, we have demonstrated orbital-order-driven altermagnetism in two-dimensional honeycomb magnets spanning \(d^1\), \(d^2\), \(d^4\), \(d^5\), and \(d^7\) electronic configurations. The resulting orbital-ordered monoclinic phases are energetically favoured over their corresponding trigonal structures and exhibit dynamical and thermal stability under the investigated conditions. These phases host pronounced nonrelativistic spin splitting, reaching a maximum magnitude of 219 meV, and support distinct even-parity altermagnetic symmetries, predominantly \(d\)-wave, alongside a \(g\)-wave contribution in TiGeS\(_3\). Beyond their electronic structures, the investigated systems exhibit substantial spin-dependent transport, with the calculated spin polarizations reaching approximately 81\% and spin-splitter angles reaching up to 40.3$^\circ$, together with appreciable longitudinal and transverse spin conductivities. These results highlight the potential of orbital-order-driven altermagnets for charge-to-spin conversion. Furthermore, we demonstrate that circularly polarized light provides a means of dynamically engineering the symmetry of the spin-splitting response. Through Floquet driving, substantial odd-parity contributions emerge, with \(p\)- and \(f\)-wave components dominating over the even-parity contributions in selected systems and bilayer configurations. In particular, the contrasting responses of trigonal and monoclinic MnCl\(_3\) bilayers under different light-propagation directions highlight the role of structural symmetry and light geometry in controlling the induced spin-splitting textures. Overall, our findings establish orbital ordering as a route to altermagnetism with substantial spin-dependent transport and demonstrate Floquet engineering as an additional means of controlling the symmetry of altermagnetic spin splitting in two-dimensional magnets.

\section{Computational Details}

In the nonrelativistic regime, charge and spin conductivities are evaluated using independent spin-resolved channels corresponding to spin-up and spin-down states along the chosen spin-quantization axis. The spin-resolved conductivity, \(\sigma_{ij}^{\uparrow,\downarrow}\), relates the corresponding charge-current density to the applied electric field through \(J_i^{\uparrow,\downarrow}=\sigma_{ij}^{\uparrow,\downarrow}E_j\), where \(E_j\) denotes the electric field applied along direction \(j\). Within the semiclassical Boltzmann transport framework and the constant relaxation-time approximation~\cite{callaway2013quantum}, the spin-resolved Ohmic conductivity is expressed in the Fermi-sea formulation as
\begin{equation}
	\sigma_{ij}^{\uparrow,\downarrow}(\mu)
	=
	\frac{e^2\tau}{\hbar^2}
	\sum_n
	\int_{\mathrm{BZ}} [d\mathbf{k}]\,
	f^0\!\left(E_{n\mathbf{k}}^{\uparrow,\downarrow};\mu,T\right)
	\frac{\partial^2 E_{n\mathbf{k}}^{\uparrow,\downarrow}}
	{\partial k_i\,\partial k_j},
	\label{eq:boltzmann_fermisea}
\end{equation}
Here, \(e\) is the magnitude of the electron charge, \(\tau\) is the relaxation time, \(E_{n\mathbf{k}}^{\uparrow,\downarrow}\) denotes the energy of band \(n\) with spin polarization up or down, and \(f^0\) is the equilibrium Fermi–Dirac distribution at chemical potential \(\mu\) and temperature \(T\). The integration is performed over the Brillouin zone, with \([d\mathbf{k}]\) denoting the appropriately normalized reciprocal-space integration measure. At zero temperature (\(T=0\) K), the Fermi–Dirac distribution reduces to the Heaviside step function:
\begin{equation}
	f^0\!\left(E_{n\mathbf{k}}^{\uparrow,\downarrow};\mu,0\right)
	=
	\Theta\!\left(\mu-E_{n\mathbf{k}}^{\uparrow,\downarrow}\right).
\end{equation}
The chemical potential \(\mu\) is varied to evaluate the energy-dependent conductivity, with the energy axis expressed relative to the reference Fermi energy \(E_F\) as \(\mu-E_F\). Under periodic boundary conditions, the Fermi-sea expression in Eq.~(14) is equivalent to the following Fermi-surface formulation:
\begin{equation}
	\sigma_{ij}^{\uparrow,\downarrow}(\mu)
	=
	-\frac{e^2\tau}{\hbar^2}
	\sum_n
	\int_{\mathrm{BZ}} [d\mathbf{k}]\,
	\frac{\partial E_{n\mathbf{k}}^{\uparrow,\downarrow}}{\partial k_i}
	\frac{\partial E_{n\mathbf{k}}^{\uparrow,\downarrow}}{\partial k_j}
	\frac{\partial f^0}{\partial E_{n\mathbf{k}}^{\uparrow,\downarrow}}.
	\label{eq:boltzmann_fermisurface}
\end{equation}

The total charge and physical spin conductivity tensors are obtained from the spin-resolved contributions as
\begin{equation}
	\sigma_{ij}^{c}
	=
	\sigma_{ij}^{\uparrow}
	+
	\sigma_{ij}^{\downarrow},
	\qquad
	\sigma_{ij}^{s}
	=
	\frac{\hbar}{2e}
	\left(
	\sigma_{ij}^{\uparrow}
	-
	\sigma_{ij}^{\downarrow}
	\right).
	\label{eq:charge_spin_conductivity}
\end{equation}
Here, \(\sigma_{ij}^{c}\) denotes the charge conductivity, whereas \(\sigma_{ij}^{s}\) denotes the physical spin conductivity associated with the chosen spin-quantization axis. In the absence of spin–orbit coupling (SOC), spin is conserved along this axis within the collinear nonrelativistic description, allowing the spin-up and spin-down conductivity channels to be evaluated independently. Their difference can give rise to finite spin-polarized conductivity components, including transverse components. In the present work, the physical spin conductivity is defined for spin current polarized along the \(z\) axis.

All calculations were carried out within density functional theory (DFT) using the \textsc{VASP} package~\cite{kresse1996vasp1,kresse1996vasp2}. 
The ion–electron interaction was described by the projector augmented-wave (PAW) method~\cite{blochl1994projector}. 
Exchange–correlation effects were treated with the Perdew–Burke–Ernzerhof (PBE) functional within the generalized gradient approximation (GGA)~\cite{perdew1996generalized}. 
A plane-wave kinetic energy cutoff of 520 eV was used, and the Brillouin zone was sampled using a $\Gamma$-centered Monkhorst–Pack $k$-mesh with a spacing of 0.02 Å$^{-1}$. 
All atomic positions and lattice parameters were optimized until the residual force on each atom was less than 0.001 eV/Å, and total energy convergence was better than $10^{-6}$ eV. 
A vacuum region exceeding 15 Å was introduced to prevent interlayer coupling between periodic images.

To account for long-range van der Waals (vdW) interactions, the DFT-D3 correction of Grimme was employed~\cite{grimme2010consistent}. The GGA+\(U\) approach~\cite{dudarev1998electron} was used to incorporate on-site Coulomb interactions in the transition-metal \(d\) orbitals. Following previous theoretical studies on two-dimensional transition-metal halides and chalcogenides, the element-specific effective Hubbard parameters (\(U_{\mathrm{eff}}=U-J\)) were adopted as follows: \(U_{\mathrm{eff}}^{\mathrm{Ti}}=4.0\) eV, \(U_{\mathrm{eff}}^{\mathrm{V}}=3.3\) eV, \(U_{\mathrm{eff}}^{\mathrm{Mn}}=3.2\) eV, and \(U_{\mathrm{eff}}^{\mathrm{Ni}}=3.0\) eV~\cite{PhysRevMaterials.5.034001}, while \(U_{\mathrm{eff}}^{\mathrm{Ru}}=2.0\) eV was used for Ru based on previous first-principles calculations~\cite{rucl3_u}. All qualitative results remain unchanged under reasonable variations of \(U\).

Maximally localized Wannier functions (MLWFs) were constructed using the \textsc{Wannier90} code~\cite{mostofi2008wannier90} from the VASP wavefunctions, using transition-metal $d$ and ligand $p$ orbitals as projectors. The resulting Wannier-interpolated tight-binding Hamiltonian was used within the \textsc{WannierBerri} framework~\cite{tsirkin2021wannierberri} to calculate the charge and spin conductivities within the semiclassical Boltzmann relaxation-time approximation, using a constant relaxation time of $\tau=1$ fs. Specifically, the Ohmic conductivity was evaluated using the Fermi-sea formulation implemented in \textsc{WannierBerri}. The Brillouin-zone integrations were performed using a dense 300$\times$300 k-point mesh for the two-dimensional systems.

All symmetry analyses were performed using \textsc{FINDSYM}~\cite{stokes2005findsym}, the Bilbao Crystallographic Server~\cite{aroyo2006bilbao,aroyo2011crystallography}, and \textsc{FINDSPINGROUP}~\cite{chen2024_spinsg_prx, chen2024_spingroup_prb110}. 
Additional visualization and pre/post-processing were carried out using \textsc{VASPKIT}~\cite{wang2021vaspkit}, \textsc{PyProcar}~\cite{herath2020pyprocar}, \textsc{SEEK-PATH}~\cite{hinuma2017seekpath}, and Computational 2D Materials Database (C2DB)~\cite{haastrup2018computational,gjerding2021recent}. 
These resources were used to determine the spin point groups, verify transformation rules for $\sigma^{s}_{ij}$, and ensure consistency with the analytical symmetry models.

To investigate the effect of circularly polarized light on
the electronic spin-splitting textures, a Floquet-based
effective tight-binding approach was employed. The
spin-resolved Wannier tight-binding Hamiltonians were
constructed separately for the two collinear spin channels.
The coupling to the time-periodic electromagnetic field
was introduced through the Peierls substitution,
\begin{equation}
	H_{ij}(\mathbf{R},t)=
	H_{ij}(\mathbf{R})
	\exp\left[
	-i\mathbf{A}(t)\cdot
	\left(\mathbf{R}+\boldsymbol{\tau}_j-
	\boldsymbol{\tau}_i\right)
	\right],
	\label{eq:peierls}
\end{equation}
where $\boldsymbol{\tau}_i$ and $\boldsymbol{\tau}_j$
denote the Wannier charge centres, and $\mathbf{R}$ is
the lattice translation vector. The vector potential
for circularly polarized light propagating along the
out-of-plane direction was expressed as
\begin{equation}
	\mathbf{A}(t)=A_0
	\left[
	\mathbf{e}_1\cos(\omega t)
	+\eta\mathbf{e}_2\sin(\omega t)
	\right],
	\label{eq:vector_potential}
\end{equation}
where $A_0=eA_{\mathrm{phys}}/\hbar$ is the
vector-potential amplitude expressed in wave-vector
units, $\mathbf{e}_1$ and $\mathbf{e}_2$ are mutually
orthogonal unit vectors perpendicular to the propagation
direction, and $\eta=\pm1$ denotes the two opposite
helicities of circular polarization.

The time-dependent Hamiltonian was expanded into
Fourier components,
\begin{equation}
	H(\mathbf{k},t)=
	\sum_{q=-\infty}^{\infty}
	H_q(\mathbf{k})e^{iq\omega t}.
	\label{eq:fourier_hamiltonian}
\end{equation}
The Fourier components were evaluated using the
Jacobi--Anger expansion. In the high-frequency regime,
the effective Hamiltonian was obtained using the
first-order van Vleck expansion,
\begin{equation}
	H_{\mathrm{eff}}(\mathbf{k})=
	H_0(\mathbf{k})+
	\sum_{q=1}^{Q}
	\frac{
		[H_q(\mathbf{k}),H_{-q}(\mathbf{k})]
	}{
		q\hbar\omega
	},
	\label{eq:van_vleck}
\end{equation}
where $Q$ is the maximum retained Fourier-harmonic
index. This procedure provides an effective description
of the periodically driven electronic system within the
high-frequency approximation
\cite{Blanes2009,Bukov2015,Oka2019}.

The calculations were performed using a photon energy of \(\hbar\omega=9.0\) eV and a vector-potential amplitude of \(A_0=0.4\) Å\(^{-1}\). The photon energy was selected following the off-resonant driving strategy discussed in Ref.~\cite{Li2026Floquet}, where a value of 9.0 eV was used to avoid hybridization between Floquet replicas. Both helicities, \(\eta=+1\) and \(\eta=-1\), were considered to examine the helicity dependence of the induced spin-splitting textures.

For each selected Wannier band, the spin splitting was
calculated as
\begin{equation}
	\Delta E(\mathbf{k})=
	E_{\downarrow}(\mathbf{k})-
	E_{\uparrow}(\mathbf{k}).
	\label{eq:floquet_spin_splitting}
\end{equation}
To distinguish its momentum-space parity components,
the total spin splitting was further decomposed into
even- and odd-in-momentum contributions using
Eqs.~(\ref{eq:even_split}) and~(\ref{eq:odd_split}).
The resulting distributions were analysed over the
two-dimensional momentum plane.

\section*{Supporting Information}
The Supplementary Information (SI) provides additional details on the crystal-field energy-level splitting in the trigonal and monoclinic structures, orbital occupation analysis and the symmetry-adapted orbital basis, structural and magnetic energetic stability, dynamical and thermal stability of the monoclinic structures, origin of the distinct angular spin-splitting textures at the VBM and CBM of TiGeS$_3$, spin-dependent transport properties of the remaining monoclinic systems, Floquet-induced spin-splitting textures in the remaining monoclinic systems, and Floquet-induced odd-parity spin splitting in bilayer MnCl$_3$.

\section*{Acknowledgments}  
S.P. acknowledges PMRF, India, for the Research Fellowship [Grant No. 1403227]. S.B. acknowledges financial support from SERB under a core research grant (Grant No. CRG/2019/000647) to set up his High Performance Computing (HPC) facility “Veena” at IIT Delhi for computational resources. We also acknowledge ‘‘Tejas’’ IoE facility of Department of Physics, IIT Delhi for HPC.

\bibliography{ref}
\end{document}